\documentclass[%
a4paper,10pt,
prd,
twocolumn,
superscriptaddress,
preprintnumbers,
nofootinbib,
nobibnotes,
amsmath,amssymb,
aps,
floatfix
]{revtex4-2}
\usepackage[title,toc,page]{appendix}
\usepackage{amsfonts,graphics,color}
\usepackage[english]{babel}
\usepackage{graphicx}
\usepackage{amsmath}
\usepackage{dcolumn}
\usepackage{bm}
\usepackage{multirow}
\usepackage{xcolor}
\usepackage{comment}
\definecolor{xlinkcolor}{cmyk}{1,1,0,0}
\usepackage[bookmarks=true, pdfnewwindow=true, colorlinks=true, linkcolor=xlinkcolor, citecolor=xlinkcolor, filecolor=xlinkcolor, urlcolor=xlinkcolor, final=true]{hyperref}
\usepackage{cleveref}

\usepackage[normalem]{ulem}
\usepackage{microtype}

\usepackage{subcaption} 
\usepackage{flushend}
\usepackage{tikz}
\usepackage{tikz-feynman}
\tikzfeynmanset{compat=1.1.0}

\begin{document}


\title{One-loop corrections to photon velocity in scalar LIV QED }

\author{Anastasia Zuzikova}
\email[\textbf{e-mail}: ]{anastasiazuzikova@gmail.com}
\thanks{}
\affiliation{Branch of Lomonosov Moscow State University in Sarov, Parkovaya 2, 607328 Sarov, Russia}

\author{Petr Satunin}
\email[\textbf{e-mail}: ]{satunin@ms2.inr.ac.ru}
\affiliation{Institute for Nuclear
Research of the Russian Academy of Sciences, 60th October Anniversary Prospect 7a, Moscow 117312, Russia}
\affiliation{Faculty of Physics, Moscow State University, Leninskiye Gory, 119991 Moscow, Russia}
\affiliation{Branch of Lomonosov Moscow State University in Sarov, Parkovaya 2, 607328 Sarov, Russia}
\date{17 December 2026}

\begin{abstract}
  We calculate the finite momentum-dependent part of the photon polarization operator in scalar quantum electrodynamics (scalar QED) with different maximal velocities for photons and scalars.  We sum one-particle irreducible diagrams into the modified photon propagator and determine the physical photon dispersion relation as the location of its pole. We show that the photon dispersion relation, as well as its group velocity, acquires one-loop momentum-dependent radiative correction, which exhibits a negative quartic momentum dependence in limit of small Lorentz violation.  We constrain the Lorentz-violating parameters for charged pions and for heavy and light millicharged scalars appearing in new-physics models.

\end{abstract}

\maketitle

\section{Introduction}
The modern understanding of physics is based on two different theories: the Standard Model and the general theory of relativity. Both theories are in good agreement with experimental data. However, it is expected that new physics will manifest itself at high-energy scales, and it is not guaranteed that the laws of the current theories remain valid at those scales. One of the possible manifestations of new physics is a weak violation of Lorentz invariance (LI).

Tiny violations of Lorentz symmetry appear in several approaches to quantum gravity \cite{Horava:2009uw}, string theory \cite{morozov:1992string}, noncommutative field theories \cite{Caroll:2001}, scenarios of the world on branes \cite{Koroteev:2009} and others.
Due to loop effects \cite{Eichhorn:2019ybe}, it should be transferred from the gravity sector to  the matter sector. Alternatively, Lorentz invariance violation (LIV) can be considered in the Standard Model of particle physics in a purely phenomenological way; see Standard Model Extension (SME) \cite{Colladay:1998fq}.

Many predictions of SME can be tested with observations and experiments, and the constraints on the corresponding parameters of SME have been established (see \cite{Kostelecky:2008ts} for Data Tables). Some constraints are simple and do not require quantum calculations (time of flight, etc.); others are the results of tree-level perturbative computations, such as constraints related to the modifications of cross-sections of particle interactions. 
The loop-level analysis of certain models with LIV is also discussed in the literature \cite{Chadha:1982qq}. Thus, Kostelecky, Lane and  Pickering \cite{Kostelecky:2001jc}  have calculated infinite parts of one loop diagrams in the quantum electrodynamics (QED) sector of the SME and renormalized the model at one loop, showing that the LIV coefficients run with the energy scale. \footnote{In \cite{Anber:2011vk} it was shown that the limiting velocity for  neutrinos  is a running parameter if the different particles in the model have different running velocities.} 
A more precise effect is that the subsequent finite LIV corrections to loop diagrams can influence the dispersion relation for the particles. A well-known analog of such an effect arises in standard QFT in an external field where LI is broken not at a fundamental level by, for example, a classical magnetic field \cite{Kuznetsov:2013sea} or in curved spacetime \cite{Hollowood:2009qz}; the photon dispersion relation acquires the loop correction.


 In the context of LIV QED finite loop corrections were treated by Cambiaso et al. \cite{Cambiaso:2014eba}, who calculated the loop correction to the electron dispersion relation in a subclass of the SME sector of QED, see also a review  related to other subclasses \cite{Ferrari:2018tps}.

LIV coefficients are usually treated using perturbation theory over small LIV parameters, in addition to perturbation over the electric charge $e$.  However, in a narrow subclass of model \cite{Kostelecky:2008ts}, LIV corrections can be treated non-perturbatively. Thus, considering LIV QED with only two parameters -- tree-level maximal velocities for photon and electron $c_\gamma$ and $c_e$, the finite correction to the photon polarization operator, non-perturbative over $c_e$, was obtained in the previous paper of one of us \cite{Satunin:2017wmk}.  Further, one-particle irreducible diagrams were summed into the LIV corrected photon propagator, which poles determine the corrected dispersion relation for free photons. We find that the photon dispersion relation acquires a nonperturbative LIV correction, which in the case of small LIV is quadratic in $c_\gamma - c_e$.


 In addition to the consideration of loop LIV corrections in fermionic QED, such effects are also treated in models with two scalar fields \cite{Carvalho:2017stg,Ageeva:2022byg, Ageev:2025bwc, Ageev:2025fqv}, and in 
 LIV scalar electrodynamics. The latter was introduced in \cite{Edwards:2018lsn} in the context of Finsler geometry.
The first attempt at one-loop renormalization was made in \cite{Furtado:2020pbe}, where only LIV coefficients for scalars were considered while the photon sector was kept Lorentz invariant. Infinite parts of two-point functions in the full model \cite{Edwards:2018lsn} were calculated  in \cite{BaetaScarpelli:2021dhz}. Altschul et al. \cite{Altschul:2022isc} calculated infinite parts of three- and four point functions and completed the renormalization procedure of LIV scalar QED. However, the calculation of finite corrections  is still missing. In this article, we provide such a calculation in a model of scalar QED with different tree-level maximal velocities for photon and charged scalar, $c_\gamma$ and $c_s$, similar to the model of \cite{Satunin:2017wmk}.



The paper is organized as follows. In Sec. \ref{sec:2}, we consider the model within the framework of SME. We find scalar and photon propagators and functions of interaction vertices. In Sec. \ref{sec:PolarOper} we calculate the photon polarization operator and find radiation correction to the photon dispersion relation in two cases. In the limit of large photon momentum the photon polarization obtains a logarithmic correction, while in the limit of small momentum the correction is quadratic. The similar model for fermions is described in \cite{Satunin:2017wmk}, and in Sec. \ref{sec:comparison} we compare this model with ours. Sec. \ref{sec:constraints} is devoted to experimental constraints on some obtained LIV parameters. Some technical details of calculations are presented in Appendices.

\section{The model}
\label{sec:2}
The Lagrangian for the Lorentz-breaking standard-model extension can be presented as a sum of the LI term and the LIV term. According to minimal SME, the Lagrangian for the scalar and gauge sectors is the following \cite{BaetaScarpelli:2021dhz}:
\begin{equation}
\begin{split}
    \mathcal{L}=&
    (\eta^{\mu\nu}+c^{\mu\nu})(D_\mu\phi)^*
    (D_\nu\phi)-m^2\phi^*\phi\\
    & -\frac{1}{4}F_{\mu\nu}F^{\mu\nu} +\frac{1}{4}\kappa_{\mu\nu\lambda\rho}F^{\mu\nu}F^{\lambda\rho}.
    \label{eq:lagrangian}
\end{split}
\end{equation}

In order for the theory to be renormalized, we retain only terms with dimensionless coefficients. The tensor $c^{\mu\nu}$ can have a symmetric real part and an antisymmetric imaginary part  \cite{Kostelecky:2001jc}. In this paper, we consider the real $c^{\mu\nu}$, so it must be completely symmetric. Without loss of generality, we can assume that $\kappa_{\mu\nu\lambda\rho}F^{\mu\nu}$ is a double traceless tensor, since any component of the trace could be redefined by renormalizing the field. We can also discard the completely antisymmetric part of $\kappa_{\mu\nu\lambda\rho}F^{\mu\nu}$, since the term $\epsilon_{\mu\nu\lambda\rho} F^{\mu\nu}F^{\lambda\rho}$ gives a total derivative that does not affect the equations of motion \cite{Kostelecky:2001jc}.

The covariant derivative is defined as usual $D_\mu=\partial_\mu-ieA_\mu$ and the electromagnetic field strength tensor $F_{\mu\nu}=\partial_\mu A_\nu-\partial_\nu A_\mu$. The Minkowski tensor has the signature $(+1,-1,-1,-1)$. The Greek indices run from 0 to 3 while the Latin indices are spacelike, taking the values 1, 2, 3. 

In this paper, we consider a special case of violation of Lorentz invariance in which the time components of the tensors are set to zero and the spatial components are characterized by a single parameter:
\begin{equation}
\begin{split}
    &c^{\mu\nu}=2c_s \cdot \delta_i^\mu \delta_j^\nu \eta^{ij};\\
    \kappa_{\mu\nu\lambda\rho}=-&c_\gamma \cdot \delta^i_\mu \delta^j_\nu \delta^k_\lambda \delta^l_\rho(\delta_{ik}\delta_{jl}-\delta_{il}\delta_{jk}).
    \end{split}
    \label{eq:coeff}
\end{equation}

The parameters $c_s$ and $c_\gamma$ are dimensionless and are expected to be extremely small, $|c_s|, |c_\gamma| \ll 1$. They quantify the fractional difference between the maximal propagation velocities of scalars and photons and the speed of light: $v_s \simeq 1 + c_s$, $v_\gamma \simeq 1 + c_\gamma$. Throughout the paper we work to first order in $c_s$ and $c_\gamma$ where a perturbative expansion is performed, but keep the full dependence on $c_s$ in the one-loop photon polarization operator, i.e. non-perturbatively in $c_s$, following \cite{Satunin:2017wmk}.

Substituting the simplified model \eqref{eq:coeff} into the Lagrangian \eqref{eq:lagrangian}, we obtain:
\begin{equation}
\begin{split}
&L= D_\mu \phi^* D^\mu \phi + 2c_s D_i \phi^*D^i \phi - m^2 \phi^* \phi - \\
&-\frac{1}{4}F_{\mu \nu} F^{\mu \nu} - \frac{1}{2}c_\gamma F_{ij} F^{ij}.
\end{split}
\label{eq:lagrangian2}
\end{equation}

The quadratic part of the Lagrangian \eqref{eq:lagrangian2} yields the following tree-level dispersion relation for complex scalars and photons, respectively,
\begin{align}
    s^{\pm}:& \quad p_0^2=m^2+(1+2c_s) \,\vec{p}\,^2; \\
    \gamma:& \quad k_0^2=(1+2c_\gamma)\, \vec{k}\,^2.
\end{align}
The tree-level scalar propagator can be obtained from the LI by the rescaling $\vec{p}^2 \to (1+2c_s)\vec{p}^2$, 
\begin{equation}
S(p)=\frac{i}{p_0^2-(1+2c_s)\vec{p}^2-m^2}.
\end{equation}

To write the photon propagator, we include the gauge fixing term (cf. \cite{Satunin:2017wmk}):
\begin{equation}
    L_{fix}=-\frac{1-2c_\gamma}{2\xi}(\partial_0 A_0+(1+2c_\gamma)\partial_i A^i)^2.
\end{equation}

Eventually, the photon propagator in ``pseudo-Lorentz'' gauge is:
\begin{equation}
        D_{\mu\nu}=-i\frac{diag(1+2c_\gamma,-1,-1,-1)}{k_0^2-(1+2c_\gamma)\vec{k}^2}.
\end{equation}

But for subsequent calculations, it is more convenient to use Coulomb gauge $\partial_iA^i=0$ (for delails see Appendix \ref{app:photon_propagator}):
\begin{equation}
\begin{split}
& V^{00}(k)=\frac{i}{\vec{k}^2}, \qquad V^{0i}=0, \qquad  \\
&V^{ij}(k)=i\frac{\delta^{ij}-\frac{k^ik^j}{\vec{k}^2}}{k_0^2-(1+2c_\gamma)\vec{k}^2}.
     \end{split}
\end{equation}

In scalar QED, there are three-point and four-point interaction vertices that are modified in the presence of LIV as follows, 

\begin{gather}
    \Gamma^\sigma_1=ie(2\hat{p}^\sigma-\hat{k}^\sigma),\\
    \Gamma_2^{\mu\nu}=2ie^2\hat{\eta}^{\mu\nu},
\end{gather}
where 
\begin{gather*}
    \hat{p}=(p_0; (1+2c_s)\vec{p});
    \qquad
    \hat{k}=(k_0;(1+2c_s)\vec{k});
    \\ \hat{\eta}^{\mu\nu}=\begin{pmatrix}
    1&0&0&0\\
    0&-(1+2c_s)&0&0 \\
    0&0& -(1+2c_s)&0 \\
    0&0&0& -(1+2c_s)
    \end{pmatrix}.
\end{gather*}

In the next section, we obtain a photon polarization operator based on the calculated relations.

\vspace{4 pt}

\section{Photon polarization operator}
\label{sec:PolarOper}

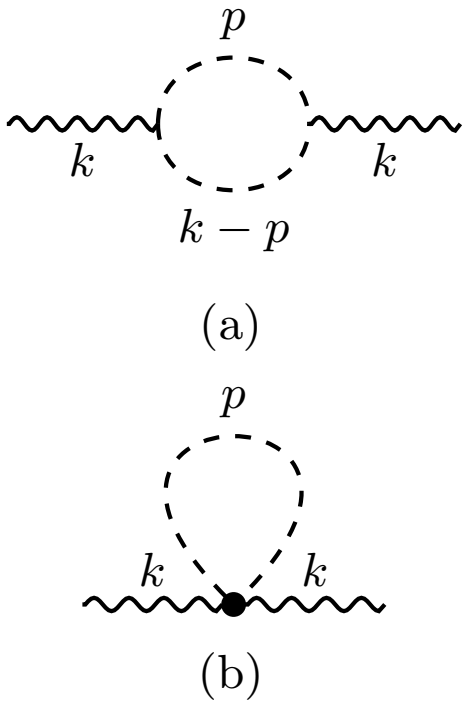
\begin{figure} [t]
\centering
\begin{subfigure} {0.4\textwidth}
\centering
\begin{tikzpicture}
    \begin{feynman}
      \vertex (i) at (0,0);
      \vertex (v) at (1,0);
      \vertex (p) at (2,0);
      \vertex (f) at (3,0);
      \diagram*{
      (i) -- [photon,thick, edge label'=\(k\)] (v),
      (v) -- [scalar,thick, half left, edge label=\(p\)] (p),
      (v) -- [scalar,thick, half right, edge label'=\(k-p\)] (p),
      (p) -- [photon,thick, edge label'=\(k\)] (f),      
      };
    \end{feynman}
\end{tikzpicture}
\caption{}
\label{fig:phi3}
\end{subfigure}
\begin{subfigure} {0.4\textwidth}
\centering
 \feynmandiagram[horizontal=a to b, layered layout]{
    a  -- [photon,thick, edge label=\(k\)] c [dot] --[scalar,thick, out=135, in=45, loop, min distance=2cm, edge label=\(p\)] c --[photon,thick, edge label=\(k\)] b,
    };
\caption{}
\label{fig:phi4}
\end{subfigure}
\caption{Feynman diagrams for two-point Green function}
\label{Fig:1}
\end{figure}

The photon polarization operator $\Pi^{\mu\nu}(k)$ in scalar QED 
includes the contributions of two diagrams, see Fig.~\ref{Fig:1}. The standard loop diagram (Fig.\ref{fig:phi3}), which includes two three-point vertices, reads 
\begin{equation}
\begin{split}
i & \Pi_1^{\mu\nu}(k) =(-ie)^2\int \frac{d^4p}{(2\pi)^4}i\frac{2\hat{p}^\mu-\hat{k}^\mu
}{p_0^2-(1+2c_s)\vec{p}^2 -m^2}\times \\
&\times i\frac{2\hat{p}^\nu-\hat{k}^\nu}
{(p_0-k_0)^2-(1+2c_s)(\vec{p}-\vec{k})^2-m^2}, 
\end{split}
\label{eq:Pi1}
\end{equation}
while the tadpole diagram (Fig.\ref{fig:phi4}) reads
\begin{equation}
    i\Pi_2^{\mu\nu}=2ie^2\int \frac{d^4p}{(2\pi)^4}\frac{i\hat{\eta}^{\mu\nu}}
{p_0^2-(1+2c_s)\vec{p}^2 -m^2}.
\label{eq:Pi2}
\end{equation}

The results obtained are in qualitative agreement with those calculated by Baeta Scarpelli in \cite{BaetaScarpelli:2021dhz} (see Appendix \ref{app:Baeta_Scarpelli}).

Using the method of dimensional regularization and summing both contributions, we obtain
\begin{equation}
\begin{split}
\Pi^{\mu\nu}= \Big( (1+2c_s)[\eta^{\mu\nu}k^2-k^\mu k^\nu]-\\
-2c_s\delta^\mu_i\delta^\nu_j[\eta^{ij}\vec{k}^2+k^ik^j] \Big)\Pi(k),
\label{eq:Pi^munu}
\end{split}
\end{equation}
where
\begin{equation}
\begin{split}
     &\Pi(k)= -\frac{e^2}{16\pi^2(\sqrt{1+2c_s})^3}\int^1_0 dx \, (2x-1)^2\times \\
    & \times \left[ \frac{2}{\epsilon}+\ln \left[ \frac{4\pi e^{-\gamma}}{ m^2-x(1-x)(k_0^2-\vec{k}^2(1+2c_s))} \right] \right].
     \end{split}
\label{eq:Pi(k)}
\end{equation}

Here, $\epsilon=4-d \xrightarrow{d \rightarrow{}4}0$, $\gamma \approx 0.5772$ --- Euler's constant. Detailed calculations can be found in Appendix \ref{app:calculating_polarization_operator}.


The next step is to renormalize polarization operator. 
Being interested in propagation of a
free photon, we apply on-shell subtraction scheme. It is implied that the photon becomes massless at all orders of the perturbation theory. In other words, renormalized operator $\Pi_R(k_0^2=(1+2c_\gamma)\vec{k}^2)=0$ or $\Pi_R(k)=\Pi(k)-\Pi(k_0^2=(1+2c_\gamma)\vec{k}^2)$.

After the renormalization procedure (see \cite{BaetaScarpelli:2021dhz, Altschul:2022isc} for details in a more general model), the photon polarization operator takes the form:
\begin{equation}
\begin{split}
    {\Pi_R(k)}= -\frac{e^2}{16\pi^2(\sqrt{1+2c_s})^3}\int^1_0 dx\, (2x-1)^2 \times \\
\times    \ln \left[ \frac{m^2}{m^2-x(1-x)\left( k_0^2-(1+2c_s)\vec{k}^2 \right)} \right]. \label{eq:operator} 
\end{split} 
\end{equation}

Let's find the sum of one-particle irreducible diagrams and calculate the contribution to the photon propagator.
The result will be as follows:
\begin{equation}
\begin{split}
   D_{ij}=&\frac{i}{1-(1+2c_s)\Pi_R(k)} \times\\
  \times &\frac{\delta^{ij}-\frac{k^ik^j}{\vec{k}^2}}{k_0^2-(1+2c_\gamma-2(c_s-c_\gamma)\Pi_R(k))\vec{k}^2},
        \end{split}
\end{equation}
\begin{equation}
    \begin{split}
    D_{00}=\frac{i}{ \big( 1-(1+2c_s)\Pi_R(k) \big)\vec{k}^2},
    \end{split}
\end{equation}
\begin{equation}
    D_{0i}^{loop}=0.
\end{equation}

As can be seen from the formulas, the structure of the denominator changed. Here $i/[1-(1+2c_s)\Pi_R(k)] $ is the usual Landau pole. But we are interested in physical pole:
\begin{equation}
    k_0^2=\vec{k}^2(1+2c_\gamma-2(c_s-c_\gamma)\Pi_R(k)),
\end{equation}
where $\Pi_R(k)$ is given by the formulas \eqref{eq:operator}.

The problem is that $\Pi_R(k)$ includes the zeroth component of the momentum $k_0$. We can obtain the explicit dependency $k_0$ from $\vec{k}$ by assuming $k_0^2=\vec{k}^2(1+2c_\gamma)$ in $\Pi_R(k)$ as a first approximation in $\alpha=\frac{e^2}{4\pi}$: 
\begin{equation}
    k_0^2=\vec{k}^2(1+2c_\gamma-2(c_s-c_\gamma) \hat{\Pi}_R(k)),
\end{equation}

where
\begin{align}
  &  {\hat{\Pi}_R(k)}= -\frac{e^2}{16\pi^2(\sqrt{1+2c_s})^3}\int^1_0 dx\, (2x-1)^2 \times  \notag \\
    &\times \ln \left[ \frac{m^2}{m^2+2x(1-x)(c_s-c_\gamma)\vec{k}^2} \right]. \label{eq:Pi}
\end{align}

Let's introduce the notation $y=\frac{2\vec{k}^2(c_s-c_\gamma)}{m^2}$ and substitute it into \eqref{eq:Pi}:
\begin{equation}
    \begin{split}
   & {\hat{\Pi}_R(k)}= -\frac{e^2}{16\pi^2(\sqrt{1+2c_s})^3}\int^1_0 dx\, (2x-1)^2 \cdot \\
    &\ln \left[ \frac{1}{1+x(1-x)y} \right] .\label{eq:Piy}
\end{split} 
\end{equation}

The logarithm in \eqref{eq:Piy} is real for all \(0<x<1\) when its argument is positive, which is equivalent to \(y>-4\). For \(y<-4\), the argument becomes negative on an interval around \(x=1/2\), and the integral acquires an imaginary part. By the optical theorem, this absorptive part corresponds to the process \(\gamma\to s\bar s\), which is kinematically allowed precisely when \(y<-4\). Thus \(y>-4\) is the condition for a real, non-decaying photon dispersion relation.

Let us calculate $\hat{\Pi}_R$ analytically:
\begin{equation}
    \begin{split}
        &\hat{\Pi}_R= -\frac{e^2}{8\pi^2(\sqrt{1+2c_s})^3} \Bigg(\frac{4}{9}+\frac{4}{3y}- \\
  & -\frac{1}{3}\left(\frac{4+y}{y} \right)^{3/2} \mbox{Artanh} \left[\sqrt{\frac{y}{4+y}} \right]\Bigg).
    \end{split}
\end{equation}

  For greater clarity, let us consider two limiting cases.  In the limit of large positive $y \gg 1$, one obtains
\begin{equation}
  \hat{\Pi}_R(k)\thicksim \frac{e^2}{48\pi^2(1+2c_s)^{3/2}} \left[ \ln y-\frac{8}{3} \right].
\end{equation}

Then, the photon dispersion relation obtains a logarithmic correction:
\begin{equation}
\begin{split}
k_0^2=\vec{k}^2 &\Bigg( 1+2c_\gamma-(c_s-c_\gamma) \frac{e^2}{24\pi^2}  \times\\
&\times \left[ \ln \left(\frac{2\vec{k}^2(c_s-c_\gamma)}{m^2} \right)-\frac{8}{3} \right] \Bigg).
\label{eq:logrelation}
\end{split}
\end{equation}

The physical velocity is defined as $c^{ph}_\gamma=\left|\frac{\partial k_0}{\partial \vec{k}} \right|$. In the case $y \gg1$:
\begin{equation}
\begin{split}
c^{ph}_\gamma=1+c_\gamma-\frac{e^2}{48\pi^2} &\left(c_s- c_\gamma \right) \times \\
&\times \left[ \ln \left({2(c_s-c_\gamma)\frac{\vec{k}^2}{m^2}} \right)-\frac{2}{3} \right].
\label{eq:log}
\end{split}
\end{equation}

In the opposite limit $|y| \ll 1$ the correction to the photon polarization operator will be linear (regardless of the sign of the $y$):
\begin{equation}
    \hat{\Pi}_R(k) = \frac{e^2}{480\pi^2(\sqrt{1+2c_s})^3} y, \qquad  |y| \ll 1.
\end{equation}

The effective photon dispersion relation acquires
an extra quartic term in the leading order:
\begin{equation}
k_0^2=\vec{k}^2 \Bigg(1+2c_\gamma- \frac{e^2}{120\pi^2}  \left[\frac{\vec{k}^2(c_s-c_\gamma)^2}{m^2} \right] \Bigg).
\label{eq:qudratic_dispersion}
\end{equation}

This can be performed with the effective mass scale:
\begin{equation}
    k_0^2=\vec{k}^2 (1+2c_\gamma)- \frac{\vec{k}^4}{M^2_{LV}},
    \label{eq:quartic}
\end{equation}
where 
\begin{equation}
M_{LV}= \frac{2\sqrt{30}\pi}{e}\frac{m}
{|c_s-c_\gamma|}.
\label{eq:M_LV}
\end{equation}

The velocity of a physical photon depends on its momentum:
\begin{equation}
c^{ph}_\gamma=1+c_\gamma-\frac{3\vec{k}^2}{2M^2_{LV}}.
\label{eq:velocity}
\end{equation}

It is worth noting that in both regimes, corrections \eqref{eq:logrelation}, \eqref{eq:quartic} appeared with a negative sign and depend only on $|c_s-c_\gamma|$

The sum of diagram into the correction to the dispersion relation according to the Dyson formula can be interpreted as a correction to the effective Lagrangian of QED. While the perturbative decomposition works, the first local operator in the perturbative decomposition reads,
\begin{equation}
    \delta \mathcal{L}_{\rm eff} = - \frac{1}{4} \frac{1}{M_{LV}^2} F_{ij} \Delta F_{ij}.
\label{eq:Lagreff}
\end{equation}
Here $\Delta$ is the Laplace operator.

\section{Comparison with fermions}
\label{sec:comparison}

We have calculated corrections to the photon velocity in scalar LIV. A similar approach was considered in  \cite{Satunin:2017wmk} for the fermion field. According to \cite{Satunin:2017wmk}:

\begin{equation}
\begin{split}
    &c^{ph}_\gamma=1+c_\gamma -\frac{e^2}{6 \pi^2}(c_e-c_\gamma) \times \\
    &\times \ln \left( 2(c_e-c_\gamma)\frac{\vec{k}^2}{m^2} \right),
    \qquad (c_e-c_\gamma)\frac{\vec{k}^2}{m^2} \gg 1;
\end{split}
\end{equation}

\begin{equation}
    c^{ph}_\gamma=1+ c_\gamma-\frac{3\vec{k}^2}{2M^2_{LV,e}}, \qquad (c_e-c_\gamma)\frac{\vec{k}^2}{m^2} \ll 1 .
\end{equation} 
Here $M_{LV,e}=\frac{\sqrt{15}\pi}{e}\frac{m}{|c_e-c_\gamma|}$ is the effective mass scale associated with Lorentz violation.

Comparing the equations for the scalar and fermion sectors, one can conclude that the corrections are identical up to the coefficients. In particular, it is worth noting that for both sectors the corrections enter with a minus sign and depend only on difference $c_s-c_\gamma$.

\section{Experimental constraints on LIV in scalar sector from photon observations}
\label{sec:constraints}

The constraint on any scalar charged particle can be extracted from the dispersion relation or the effective photon Lagrangian. The first type of constraint comes from measurements of the time-of-flight of the photons from
distant astrophysical sources. According to eq.~\eqref{eq:velocity}, photons with higher energies are expected to arrive at the detector later than low-energy ones. Experimental constraints on the time-of-flight difference make it possible to estimate the effective mass scale of the LIV. The current timing constraint based on Fermi LAT data of  GRB090510 (gamma rays energy up to $E_k \sim 30$ GeV) \cite{Vasileiou:2013}  reads, in the case of the quartic dispersion relation,  
\begin{equation}
    M_{LV} \geq 1.3 \times 10^{11} \;\mathrm{GeV}
\end{equation}
at $95\%$ CL. Using the formula \eqref{eq:M_LV}, we can evaluate:
\begin{equation}
    |c_s-c_\gamma| <8.7 \cdot 10^{-10} \left( \frac{e}{e_s} \right) \left( \frac{m_s}{\rm GeV} \right).
    \label{Mcond-1}
\end{equation}
The condition $y \ll 1$, or 
\begin{equation}
    2  |c_s-c_\gamma| E_k^2 \ll m_s^2
    \label{eq:exp_condition}
\end{equation}
is assumed.

Another way to constrain $M_{LV}$ is to analyze the modifications of rates of QED processes. The Lagrangian with \eqref{eq:Lagreff} leads, among others, to a modification of the Bethe-Heitler cross-section \cite{Rubtsov:2012kb} -- pair production in the Coulomb field of nuclei. This process governs the formation of atmospheric showers, which are detected by ground-based experiments. The constraint based on the detection of the most energetic photon primaries (photon energy $E_k \simeq 500$ TeV)
\cite{Satunin:2021vfx} reads
\begin{equation}
M_{\rm LIV,2} > 1.7  \times 10^{13} \,\mbox{GeV}
\end{equation}
at $95\%$ CL, and, assuming condition \eqref{eq:exp_condition}, therefore,
\begin{equation}
    |c_s-c_\gamma| <6.7 \cdot 10^{-12} \left( \frac{e}{e_s} \right) \left( \frac{m_s}{\rm GeV} \right).
    \label{Mcond-2}
\end{equation}
However, secondary photons in showers induced by hadron primaries are two orders of magnitude more energetic. The constraint based on the non-suppression of photon subshowers in hadron showers reads (energy of secondary photons up to $E_k \simeq 10^{18}$ eV) \cite{Martynenko:2026yau}, 
\begin{equation}
M_{\rm LIV,2} > 6.5 \times 10^{18} \,\mbox{GeV}
\end{equation}
at $95\%$ CL and, taking into account \eqref{eq:exp_condition},
\begin{equation}
    |c_s-c_\gamma| <1.7 \cdot 10^{-17} \left( \frac{e}{e_s} \right) \left( \frac{m_s}{\rm GeV} \right).
    \label{Martynenko-mass}
\end{equation}
In contrast to the quartic dispersion relation, the logarithmic dispersion relation \eqref{eq:log} has not yet been tested against experimental data.

Further, we discuss the bounds  on some types of scalar particles.

\paragraph{Charged pions $\pi^\pm$.} The effective theory of the interaction of charged pions with photons is scalar electrodynamics \cite{Gasser:1983yg}. Thus, we can obtain the correction  of LIV pions to the photon dispersion relation. 

The current constraint on $c_\pi$  taken from atmospheric showers reads  $c_\pi < 10^{-(9 \div 11)}$ \cite{Altschul:2007vc}. 

Assuming  the quartic dispersion relation, we calculate the estimated constraints taking $m_s = m_\pi  = 140$~MeV \eqref{Mcond-1}, \eqref{Mcond-2} and \eqref{Martynenko-mass}, and a posteriori check the validity with the condition \eqref{eq:exp_condition} and photon energies $E_k$ given earlier in the text. It turns out that for both Bethe-Heitler results \eqref{Mcond-2} and \eqref{Martynenko-mass}, the quartic dispersion relation condition \eqref{eq:exp_condition} fails; the timing constraint  \eqref{Mcond-1} reads exactly 
\begin{equation}
    |c_\pi - c_\gamma| < 1.2\times 10^{-10}.
\end{equation}
This constraint is of the same order of magnitude as the existing one \cite{Altschul:2007vc}.


 \paragraph{Heavy millicharged new physics particle}

 Consider a new scalar particle with a small electric charge called a millicharged particle (mCP) \cite{HOLDOM1986196}.  A heavy mCP  (the boundary mass depends on the necessary photon energy $E_k$, see \eqref{eq:exp_condition}) produces a quartic photon dispersion relation \eqref{eq:quartic}. The corresponding constraint reads \eqref{Mcond-1}, \eqref{Mcond-2} or \eqref{Martynenko-mass}. 

 \paragraph{Light millicharged new physics particle}

Millicharged scalar particles with tiny masses are also considered in the literature as dark sector particles \cite{Brahm:1989jh}. The corresponding constraints on their electric charge can be $10^{-20}$ or less \cite{Dmitrieva:2026ges} for masses $m_S < 10^{-12}$ eV. The condition $y \ll 1$ \eqref{eq:exp_condition} due to very tiny masses leads to sensitivity only for extremely small $c_s$; a consideration of larger $c_s$  leads to a logarithmic dispersion relation \eqref{eq:logrelation}. We leave the task of establishing the corresponding constraints to  future work.





\section{Conclusions}
In this paper, we have considered the model of the Standard Model Extension with special Lorentz violation terms, characterized by two parameters: $c_s$ and $c_\gamma$. They can be interpreted as a deviation in the scalar and photon velocities and are expected to be extremely small.

We have calculated the photon propagator in the one-loop level and obtained a dispersion relation. There are two different regimes where the correction to the photon group velocity becomes quadratic in momentum or logarithmic. It is worth noting that our results for scalars coincide with the similar theory for fermions \cite{Satunin:2017wmk} up to the coefficient. In both models, corrections have been entered with a negative sign and both depend only on difference $c_s-c_\gamma$.

Experimental constraints have been considered; in particular, experimental data make it possible to obtain the lower bound for $M_{LV}$ \eqref{eq:M_LV}. Knowing this, we were able to estimate the expression $c_s-c_\gamma$. In the quartic regime (heavy scalars) the best constraint is $|c_s-c_\gamma| <1.7 \cdot 10^{-17} \left( \frac{e}{e_s} \right) \left( \frac{m_s}{\rm GeV} \right)$, coming from the non-suppression of photon subshowers in hadron-induced showers.
For charged pions, this gives $|c_\pi-c_\gamma|<1.2\times10^{-10}$,
which has the same order as \cite{Altschul:2007vc}. The logarithmic regime has not yet been tested experimentally and remains a target for future gamma-ray observations.

\section*{Acknowledgements}

The authors thank Dmitry Ageev, Yulia Ageeva and Bulat Farkhtdinov  for helpful discussions.

\appendix
\section{Photon propagator in Coulomb gauge} \label{app:photon_propagator}

The equation of motion obtained from the lagrangian \eqref{eq:lagrangian2} will be as follows:
\begin{equation}
\begin{split}
 &-\Big(-\partial_0 \partial^i+\partial_i \partial^i \Big)A_0-\Big(\partial_0 \partial^0-\partial_i \partial^0+(1+2c_\gamma)\cdot \\
 &\cdot \partial_j \partial^j \Big)A_i  
 - \Big( -\partial_j \partial^i \Big) (1+2c_\gamma) A_j=0.
 \end{split}
\end{equation}

Accurate to the full derivative, they reduce to:
\begin{equation}
 -\Big(\partial_i \partial^i \Big)A_0-\Big(\partial_0 \partial^0+(1+2c_\gamma)\partial_j \partial^j \Big)A_i =0.
\end{equation}

Decomposing $A_i$ into a transverse part
\begin{equation}
    A_i=\left(\delta^{ij}-\frac{k^ik^j}{\vec{k}^2} \right)A_j
\end{equation}
we obtain explicit operators, acting on time- and partial- part of the photon field
\begin{equation}
\begin{split}
   & -(\partial_i\partial^i)A_0=0; \\
  &  -\Big(\partial_0 \partial^0+(1+2c_\gamma)\partial_j \partial^j \Big)A_i =0.
    \end{split}
\end{equation}

Finally, we calculate the photon propagator componentwise:
\begin{equation}
\begin{split}
    V^{00}(k)=\frac{i}{\vec{k}^2}, \qquad V^{0i}=0, \\
    \qquad V^{ij}(k)=i\frac{\delta^{ij}-\frac{k^ik^j}{\vec{k}^2}}{k_0^2-(1+2c_\gamma)\vec{k}^2}.
    \end{split}
\end{equation}

\section{Calculating photon polarization operator} \label{app:calculating_polarization_operator}

We sum the contributions from two diagrams:

\begin{equation}
\begin{split}
i & \Pi_1^{\mu\nu}(k) =(-ie)^2\int \frac{d^4p}{(2\pi)^4}i\frac{2\hat{p}^\mu-\hat{k}^\mu
}{p_0^2-(1+2c_s)\vec{p}^2 -m^2}\times \\
&\times i\frac{2\hat{p}^\nu-\hat{k}^\nu}
{(p_0-k_0)^2-(1+2c_s)(\vec{p}-\vec{k})^2-m^2}, 
\end{split}
\end{equation}
which corresponds to the polarization of the vacuum Fig.\ref{fig:phi3}, and 
\begin{equation}
    i\Pi_2^{\mu\nu}=2ie^2\int \frac{d^4p}{(2\pi)^4}\frac{i\hat{\eta}^{\mu\nu}}
{p_0^2-(1+2c_s)\vec{p}^2 -m^2}
\label{B2}
\end{equation}
from the tadpole diagram Fig.\ref{fig:phi4}.

It is easy to see, that \eqref{B2} does not depend on $k$. For subsequent calculations, we will multiply the numerator and denominator by $[(p_0-k_0)^2-(1+2c_s)(\vec{p}-\vec{k})^2-m^2]$.

Calculations and renormalization procedure give us 
\begin{equation}
\begin{split}
&i\Pi_1^{\mu\nu}(k)= \frac{-ie^2}{(4\pi)^2(\sqrt{1+2c_s})^3} \int^1_0 dx \\
& \Bigg\{ 2\hat{\eta}^{\mu\nu} \Big[m^2-x(1-x)(k_0^2-(1+2c_s)\vec{k}^2) \Big]- \\
&-(2x-1)^2\hat{k}^\mu \hat{k}^\nu \Bigg\}
\Bigg[\frac{2}{\epsilon}-ln \bigg(m^2-x(1-x) \cdot \\
& \cdot(k_0^2-(1+2c_s)\vec{k}^2) \bigg)-\gamma+ln(4\pi) \Bigg];
\label{eq:B3}
\end{split}
\end{equation}
\begin{equation}
    \begin{split}
  & i\Pi_2^{\mu\nu}(k)= \frac{-ie^2}{(4\pi)^2(\sqrt{1+2c_s})^3}\int^1_0 dx \\
  &\hat{\eta}^{\mu\nu} \Bigg\{-2 \Big[m^2-x(1-x)(k_0^2-(1+2c_s)\vec{k}^2) \Big]+ \\
  &+\bigg[ k_0^2-\vec{k}^2(1+2c_s) \bigg](2x-1)^2 \Bigg\} \Bigg[\frac{2}{\epsilon}- \\
  &-ln\bigg(m^2-x(1-x) \cdot (k_0^2-(1+2c_s)\vec{k}^2)
\bigg)-\\
&
-\gamma+ln(4\pi) \Bigg].
\label{eq:B4}
\end{split}
\end{equation}

After summing \eqref{eq:B3} and \eqref{eq:B4}, the photon polarization operator takes the form:
\begin{equation}
    \Pi^{\mu\nu}=[\hat{\eta}^{\mu\nu}(k_0^2-(1+2c_s)\vec{k}^2)-\hat{k}^{\mu}\hat{k}^{\nu}]\Pi(k),
\label{C5}
\end{equation}
where $\Pi(k)$ is given by the \eqref{eq:Pi(k)}.

Let us write the photon polarization operator as follows:
\begin{equation}
\begin{split}
    \Pi^{\mu\nu}= \Big(A[\eta^{\mu\nu}k^2-k^\mu k^\nu] &+ \\
    +B\delta^\mu_i\delta^\nu_j[\eta^{ij}\vec{k}^2+k^ik^j] &\Big)\Pi(k),
\label{C6}
\end{split}
\end{equation}
where $A$ and $B$ are unknown coefficients. To find them, multiply \eqref{C5} and \eqref{C6} by $\eta_{\mu\nu}$ and equate the right parts:
\begin{equation}
\begin{split}
   & A [4k^2-k^2]+B\eta_{ij}[\eta^{ij}\vec{k}^2+k^ik^j]= \\
    &=\Big[1+3(1+2c_s)\Big](k_0^2-(1+2c_s)\vec{k}^2)-\\
    &-(k_0^2-(1+2c_s)^2\vec{k}^2).
    \end{split}
\end{equation}

Converting them:
\begin{equation}
3k^2A+2B\vec{k}^2=3[1+2c_s]k^2-4c_s\vec{k}^2,
\end{equation}
we find coefficients:
\begin{equation}
    A=(1+2c_s); \qquad B=-2c_s.
\end{equation}
Finally, we can write $\Pi^{\mu\nu}$:
\begin{equation}
\begin{split}
    \Pi^{\mu\nu}= &\Big( (1+2c_s)[\eta^{\mu\nu}k^2-k^\mu k^\nu]- \\
&-2c_s\delta^\mu_i\delta^\nu_j[\eta^{ij}k_i^2+k^ik^j] \Big)\Pi(k),
    \end{split}
\end{equation}
which corresponds to \eqref{eq:Pi^munu}.

\section{Comparing contributions of the diagrams with the article}
\label{app:Baeta_Scarpelli}

In this Appendix, we compare two results for the photon polarization operator in scalar QED: the result of Baeta Scarpelli et al. \cite{BaetaScarpelli:2021dhz}, first order of LIV tensor $c_{\mu\nu}$, and our result \eqref{eq:Pi^munu}, \eqref{eq:Pi(k)} obtained for a narrow one-parametric subclass of the model $c^{\mu\nu}=2c_s \cdot \delta_i^\mu \delta_j^\nu \eta^{ij}$ 
in the case of an intersection of these two limits: first order on small  $c_s$.

\begin{figure}[htbp]
\centering

\begin{tikzpicture}[
    scale=0.6,
    wavy/.style={decorate, decoration={snake, amplitude=0.6mm, segment length=2.5mm}},
    loop/.style={thin, densely dashed},
    cross/.style={line width=1pt, line cap=round},
    label/.style={font=\bfseries}
]

\begin{scope}[shift={(0,0)}]
    \draw[loop] (0,0) circle (1);
    \draw[wavy] (-2.5,0) -- (-1,0);
    \draw[wavy] (1,0) -- (2.5,0);
    \draw[cross] (-1.1,-0.1) -- (-0.9,0.1);
    \draw[cross] (-1.1,0.1) -- (-0.9,-0.1);
    \node[label] at (0,-1.5) {(a)};
\end{scope}

\begin{scope}[shift={(6,0)}]
    \draw[loop] (0,0) circle (1);
    \draw[wavy] (-2.5,0) -- (-1,0);
    \draw[wavy] (1,0) -- (2.5,0);
    \draw[cross] (0.9,-0.1) -- (1.1,0.1);
    \draw[cross] (0.9,0.1) -- (1.1,-0.1);
    \node[label] at (0,-1.5) {(b)};
\end{scope}

\begin{scope}[shift={(0,-3.5)}]
    \draw[loop] (0,0) circle (1);
    \draw[wavy] (-2.5,0) -- (-1,0);
    \draw[wavy] (1,0) -- (2.5,0);
    \draw[cross] (-0.1,0.9) -- (0.1,1.1);
    \draw[cross] (-0.1,1.1) -- (0.1,0.9);
    \node[label] at (0,-1.5) {(c)};
\end{scope}

\begin{scope}[shift={(6,-3.5)}]
    \draw[loop] (0,0) circle (1);
    \draw[wavy] (-2.5,0) -- (-1,0);
    \draw[wavy] (1,0) -- (2.5,0);
    \draw[cross] (-0.1,-1.1) -- (0.1,-0.9);
    \draw[cross] (-0.1,-0.9) -- (0.1,-1.1);
    \node[label] at (0,-1.7) {(d)};
\end{scope}

\begin{scope}[shift={(0,-7)}]
    \draw[loop] (0,0) circle (1);
    \draw[wavy] (-2.5,-1) -- (2.5,-1); 
    \draw[cross] (-0.1,-1.1) -- (0.1,-0.9);
    \draw[cross] (-0.1,-0.9) -- (0.1,-1.1);
    \node[label] at (0,-1.7) {(e)};
\end{scope}

\begin{scope}[shift={(6,-7)}]
    \draw[loop] (0,0) circle (1);
    \draw[wavy] (-2.5,-1) -- (2.5,-1); 
    \draw[cross] (-0.1,0.9) -- (0.1,1.1);
    \draw[cross] (-0.1,1.1) -- (0.1,0.9);
    \node[label] at (0,-1.7) {(f)};
\end{scope}

\end{tikzpicture}

\caption{One-loop diagrams in scalar LIV theory. Crosses means insertions of LV parameters.
}
\label{fig:loops}
\end{figure}
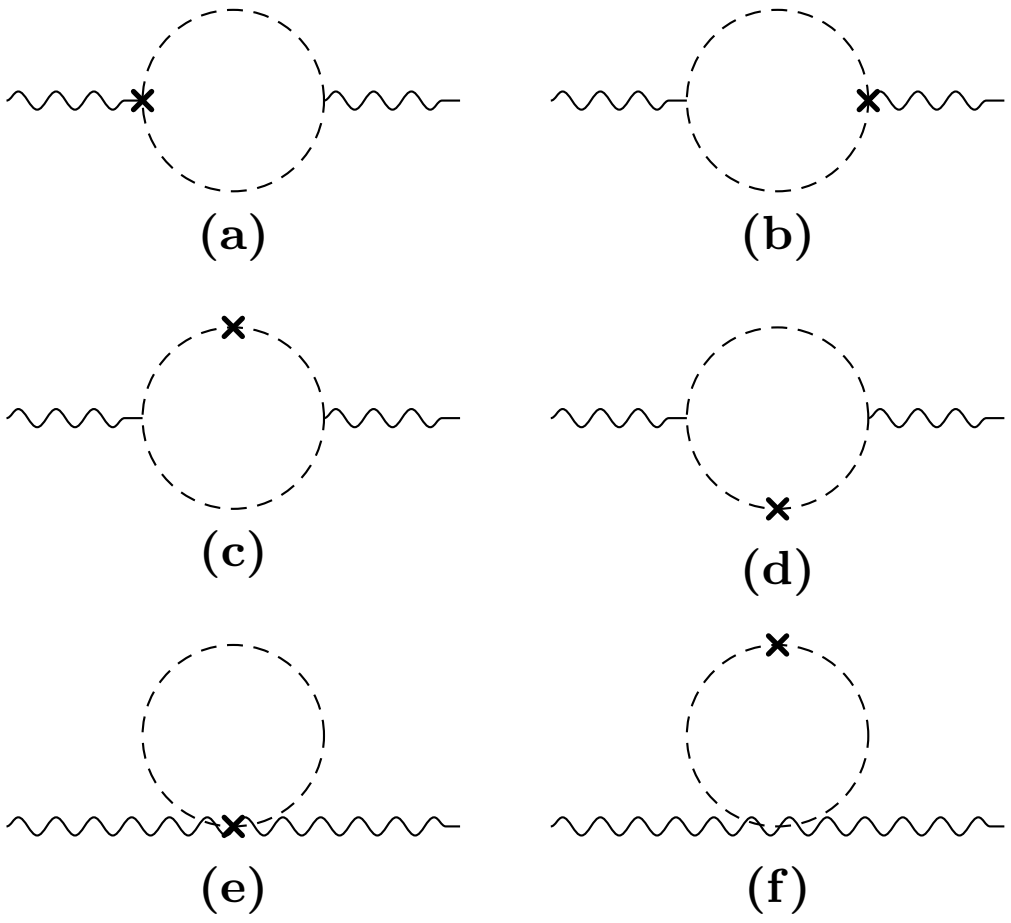

Baeta Scarpelli et al. \cite{BaetaScarpelli:2021dhz} have shown that the Lagrangian \eqref{eq:lagrangian} leads to $6$ different insertions to the photon polarization operator in the first order on $c_{\mu\nu}$; see Fig.~\ref{fig:loops}. 
These insertions are given by the formulas
\begin{equation}
\begin{split}
\Pi^{\mu\nu}_{(a)} &= -\frac{c^{\alpha\mu}}{2} \int \frac{d^4p}{(2\pi)^4} \frac{(2p+k)_\alpha(2p+k)^\nu}{[p^2-m^2][(p+k)^2-m^2]} ; \\
\Pi^{\mu\nu}_{(b)} &= -\frac{c^{\alpha\nu}}{2} \int \frac{d^4p}{(2\pi)^4} \frac{(2p+k)^\mu(2p+k)_\alpha}{[p^2-m^2][(p+k)^2-m^2]} ; \\
\Pi^{\mu\nu}_{(c)} &= \frac{c^{\alpha\beta}}{2} \int \frac{d^4p}{(2\pi)^4} \frac{(2p+k)^\mu(2p+k)^\nu p_\alpha p_\beta}{[p^2-m^2]^2[(p+k)^2-m^2]} ; \\
\Pi^{\mu\nu}_{(d)} &= \frac{c^{\alpha\beta}}{2} \int \frac{d^4p}{(2\pi)^4} \frac{(2p+k)^\mu(2p+k)^\nu(p+k)_\alpha(p+k)_\beta}{[p^2-m^2][(p+k)^2-m^2]^2} ; \\
\Pi^{\mu\nu}_{(e)} &= -\eta^{\mu\nu} c^{\alpha\beta} \int \frac{d^4p}{(2\pi)^4} \frac{p_\alpha p_\beta}{(p^2-m^2)^2} ; \\
\Pi^{\mu\nu}_{(f)} &= c^{\mu\nu} \int \frac{d^4p}{(2\pi)^4} \frac{1}{(p^2-m^2)^2} .
\end{split}
\label{eq:I_(i)}
\end{equation}

It is easy to show that \eqref{eq:Pi1} and \eqref{eq:Pi2} correspond to \eqref{eq:I_(i)} under the condition:
\begin{equation}
c^{\mu\nu}=2c_s \cdot \delta_i^\mu \delta_j^\nu \eta^{ij};
\end{equation}

Make calculations explicitly. Rewrite \eqref{eq:Pi1} and \eqref{eq:Pi2} considering $c_s \ll 1$ in the form:
\begin{equation}
\begin{split}
   & \Pi_1^{\mu\nu}=(\Pi_1^{\mu\nu})^{LI}-\frac{3}{2}(2c_s)(\Pi_1^{\mu\nu})^{LI}-\\
   &-ie^2 (2c_s) \delta^\mu_i \delta^\nu_j\int \frac{d^4p}{(2\pi)^4}\frac{2p^i-k^i
}{p^2 -m^2} \frac{2p^j-k^j}
{(p-k)^2-m^2} ;\\
&
\Pi_2^{\mu\nu}=(\Pi_2^{\mu\nu})^{LI}-\frac{3}{2}(2c_s)(\Pi_2^{\mu\nu})^{LI}+\\
&+2ie^2(2c_s)\delta^\mu_i\delta^\nu_j\int \frac{d^4p}{(2\pi)^4}\frac{\eta^{ij}}
{p^2 -m^2} .
\label{B4}
\end{split}
\end{equation}

We use relations:
\begin{equation}
    \int d^4p\frac{\vec{p}^2}{(p^2-m^2)^2}=-\frac{3}{2}\int d^4p \frac{1}{p^2-m^2};
\end{equation}
\begin{equation}
\begin{split}
&   \frac{3}{2} \int \frac{d^4p}{(2\pi)^4}\frac{2p^\mu-k^\mu
}{p^2-m^2} \frac{2p^\nu-k^\nu}
{(p-k)^2-m^2} =  \\
&\int \frac{d^4p}{(2\pi)^4}\frac{2p^\mu-k^\mu
}{(p^2-m^2)^2} \frac{2p^\nu-k^\nu}
{(p-k)^2-m^2} (\vec{p})^2.
\end{split}
\end{equation}

So, \eqref{B4} will be rewritten as:
\begin{equation}
\begin{split}
&    \Pi_1^{\mu\nu}=(\Pi_1^{\mu\nu})^{LI}+ie^2\frac{c^{\alpha\beta}}{2}\int \frac{d^4p}{(2\pi)^4}\frac{2p^\mu-k^\mu
}{(p^2-m^2)^2} \cdot \\
& \cdot\frac{2p^\nu-k^\nu}
{(p-k)^2-m^2} p_\alpha p_\beta+ie^2\frac{c^{\alpha\beta}}{2}\int \frac{d^4p}{(2\pi)^4}\cdot \\
&\cdot\frac{2p^\mu-k^\mu
}{p^2-m^2} \frac{2p^\nu-k^\nu}
{[(p-k)^2-m^2]^2} (p-k)_\alpha (p-k)_\beta- \\
&-ie^2\frac{c^{\alpha \mu}}{2} \int \frac{d^4p}{(2\pi)^4}\frac{(2p-k)_\alpha(2p-k)^\nu}{[p^2-m^2][(k+p)^2-m^2]}-\\
&-ie^2\frac{c^{\alpha \nu}}{2} \int \frac{d^4p}{(2\pi)^4}\frac{(2p-k)_\alpha(2p-k)^\mu}{[p^2-m^2][(k+p)^2-m^2]},
\end{split}
\end{equation}
which is the sum of $\Pi^{\mu\nu}_{(a)}, \Pi^{\mu\nu}_{(b)}, \Pi^{\mu\nu}_{(c)},\Pi^{\mu\nu}_{(d)}$ \eqref{eq:I_(i)} accurate to $ie^2$.

Similarly,
\begin{equation}
\begin{split}
  &  \Pi_2^{\mu\nu}=(\Pi_2^{\mu\nu})^{LI}-2ie^2\eta^{\mu\nu}c^{\alpha\beta}\int\frac{d^4p}{(2\pi)^4}\frac{p_\alpha p_\beta}{(p^2-m^2)^2}+ \\
&+2ie^2c^{\mu\nu}  \int \frac{d^4p}{(2\pi)^4}\frac{1}
{p^2 -m^2},
\end{split}
\end{equation}
which corresponds to twice the sum of $\Pi^{\mu\nu}_{(e)}$ and $\Pi^{\mu\nu}_{(f)}$ from \eqref{eq:I_(i)} accurate to the coefficient $ie^2$.

\bibliography{biblio}   

@article{Horava:2009uw,
  author = {Horava, Petr},
  title = {Quantum gravity at a Lifshitz point},
  journal = {Phys. Rev. D},
  volume = {79},
  pages = {084008},
  year = {2009},
  doi = {10.1103/PhysRevD.79.084008},
  url = {https://doi.org/10.1103/PhysRevD.79.084008},
  eprint = "hep-ph/0104300",
  archivePrefix = "arXiv"
}

@article{Kostelecky:2001jc,
    author = "Kostelecky, V. Alan and Lane, Charles D. and Pickering, Austin G. M.",
    title = "{One loop renormalization of Lorentz violating electrodynamics}",
    eprint = "hep-th/0111123",
    archivePrefix = "arXiv",
    reportNumber = "IUHET-442",
    doi = "10.1103/PhysRevD.65.056006",
    journal = "Phys. Rev. D",
    volume = "65",
    pages = "056006",
    year = "2002"
}

@article{Ageev:2025fqv,
    author = "Ageev, Dmitry S. and Ageeva, Yulia A.",
    title = "{Disparity in sound speeds: Implications for elastic unitarity and the effective potential in quantum field theory}",
    eprint = "2505.07794",
    archivePrefix = "arXiv",
    primaryClass = "hep-th",
    reportNumber = "INR-TH-2025-005",
    doi = "10.1103/dbd6-hcxy",
    journal = "Phys. Rev. D",
    volume = "113",
    number = "12",
    pages = "125009",
    year = "2026"
}

@article{Ageev:2025bwc,
    author = "Ageev, Dmitry S. and Ageeva, Yulia A.",
    title = "{One-loop renormalization of anisotropic two-scalar quantum field theories}",
    eprint = "2512.19670",
    archivePrefix = "arXiv",
    primaryClass = "hep-th",
    reportNumber = "INR-TH-2025-024",
    doi = "10.1103/3ryd-3hx4",
    journal = "Phys. Rev. D",
    volume = "113",
    number = "12",
    pages = "125010",
    year = "2026"
}

@article{Ageeva:2022byg,
    author = "Ageeva, Yuliya Aleksandrovna and Petrov, Pavel Konstantinovich",
    title = "{Unitarity relation and unitarity bounds for scalars with different sound speeds}",
    eprint = "2206.03516",
    archivePrefix = "arXiv",
    primaryClass = "hep-th",
    reportNumber = "INR-TH-2022-011",
    doi = "10.3367/UFNe.2022.11.039259",
    journal = "Phys. Usp.",
    volume = "66",
    number = "11",
    pages = "1134--1141",
    year = "2023"
}

@article{Satunin:2017wmk,
    author = "Satunin, Petr",
    title = "{One-loop correction to the photon velocity in Lorentz-violating QED}",
    eprint = "1705.07796",
    archivePrefix = "arXiv",
    primaryClass = "hep-th",
    reportNumber = "INR-TH-2017-016",
    doi = "10.1103/PhysRevD.97.125016",
    journal = "Phys. Rev. D",
    volume = "97",
    number = "12",
    pages = "125016",
    year = "2018"
}

@article{Kostelecky:2008ts,
    author = "Kostelecky, V. Alan and Russell, Neil",
    title = "{Data Tables for Lorentz and CPT Violation}",
    eprint = "0801.0287",
    archivePrefix = "arXiv",
    primaryClass = "hep-ph",
    reportNumber = "IUHET-511, IUHET-584, IUHET-591, IUHET-608, IUHET-624, IUHET-627",
    doi = "10.1103/RevModPhys.83.11",
    journal = "Rev. Mod. Phys.",
    volume = "83",
    pages = "11--31",
    year = "2011"
}

@article{Colladay:1998fq,
    author = "Colladay, Don and Kostelecky, V. Alan",
    title = "{Lorentz violating extension of the standard model}",
    eprint = "hep-ph/9809521",
    archivePrefix = "arXiv",
    reportNumber = "IUHET-359",
    doi = "10.1103/PhysRevD.58.116002",
    journal = "Phys. Rev. D",
    volume = "58",
    pages = "116002",
    year = "1998"
}

@article{Cambiaso:2014eba,
    author = "Cambiaso, Mauro and Lehnert, Ralf and Potting, Robertus",
    title = "{Asymptotic states and renormalization in Lorentz-violating quantum field theory}",
    eprint = "1401.7317",
    archivePrefix = "arXiv",
    primaryClass = "hep-th",
    doi = "10.1103/PhysRevD.90.065003",
    journal = "Phys. Rev. D",
    volume = "90",
    number = "6",
    pages = "065003",
    year = "2014"
}

@article{Furtado:2020pbe,
  author        = {Furtado, J. and Filho, R. M. M. Costa and Assun{\c{c}}{\~a}o, J. F.},
  title         = {Lorentz-violating scalar QED renormalization},
  journal       = {arXiv preprint arXiv:2004.05680},
  eprint        = {2004.05680},
  archivePrefix = {arXiv},
  primaryClass  = {hep-th},
  month         = apr,
  year          = {2020}
}

@article{BaetaScarpelli:2021dhz,
    author = "Ba{\^e}ta Scarpelli, A. P. and Felipe, J. C. C. and Brito, L. C. T. and Petrov, A. Yu.",
    title = "{One-loop calculations in CPT-even Lorentz-breaking scalar QED}",
    eprint = "2111.14257",
    archivePrefix = "arXiv",
    primaryClass = "hep-th",
    doi = "10.1142/S0217732322501000",
    journal = "Mod. Phys. Lett. A",
    volume = "37",
    number = "16",
    pages = "2250100",
    year = "2022"
}

@article{Altschul:2022isc,
    author = "Altschul, B. and Brito, L. C. T. and Felipe, J. C. C. and Karki, S. and Lehum, A. C. and Petrov, A. Yu.",
    title = "{Three- and four-point functions in CPT-even Lorentz-violating scalar QED}",
    eprint = "2211.11399",
    archivePrefix = "arXiv",
    primaryClass = "hep-th",
    doi = "10.1103/PhysRevD.107.045005",
    journal = "Phys. Rev. D",
    volume = "107",
    number = "4",
    pages = "045005",
    year = "2023"
}

@article{Anber:2011vk,
  author        = {Anber, Mohamed M. and Donoghue, John F.},
  title         = {Limiting Velocities as Running Parameters and Superluminal Neutrinos},
  journal       = {arXiv preprint arXiv:1110.0132},
  eprint        = {1110.0132},
  archivePrefix = {arXiv},
  primaryClass  = {hep-ph},
  month         = oct,
  year          = {2011}
}

@article{Eichhorn:2019ybe,
    author = "Eichhorn, Astrid and Platania, Alessia and Schiffer, Marc",
    title = "{Lorentz invariance violations in the interplay of quantum gravity with matter}",
    eprint = "1911.10066",
    archivePrefix = "arXiv",
    primaryClass = "hep-th",
    doi = "10.1103/PhysRevD.102.026007",
    journal = "Phys. Rev. D",
    volume = "102",
    number = "2",
    pages = "026007",
    year = "2020"
}

@article{Carvalho:2017stg,
    author = "Carvalho, P. R. S. and Sena-Junior, M. I.",
    title = "{Critical properties of scalar field theory with Lorentz violation: Exact treatment of Lorentz-violating mechanism}",
    eprint = "1803.00069",
    archivePrefix = "arXiv",
    primaryClass = "hep-th",
    doi = "10.1016/j.aop.2017.10.016",
    journal = "Annals Phys.",
    volume = "387",
    pages = "290--298",
    year = "2017"
}

@article{Edwards:2018lsn,
    author = "Edwards, Benjamin R. and Kostelecky, V. Alan",
    title = "{Riemann{\textendash}Finsler geometry and Lorentz-violating scalar fields}",
    eprint = "1809.05535",
    archivePrefix = "arXiv",
    primaryClass = "hep-th",
    doi = "10.1016/j.physletb.2018.10.011",
    journal = "Phys. Lett. B",
    volume = "786",
    pages = "319--326",
    year = "2018"
}

@article{Vasileiou:2013,
  author       = {Vasileiou, V. and Jacholkowska, A. and Piron, F. and Bolmont, J. and Couturier, C. and Granot, J. and Stecker, F. W. and Cohen-Tanugi, J. and Longo, F.},
  title        = {Constraints on Lorentz invariance violation from Fermi-Large Area Telescope observations of gamma-ray bursts},
  journal      = {Phys. Rev. D},
  volume       = {87},
  issue        = {12},
  pages        = {122001},
  year         = {2013},
  doi          = {10.1103/PhysRevD.87.122001},
  url          = {https://journals.aps.org/prd/abstract/10.1103/PhysRevD.87.122001}
}

@article{Ferrari:2018tps,
    author = "Ferrari, A. F. and Nascimento, J. R. and Petrov, A. Yu",
    title = "{Radiative corrections and Lorentz violation}",
    eprint = "1812.01702",
    archivePrefix = "arXiv",
    primaryClass = "hep-th",
    doi = "10.1140/epjc/s10052-020-8000-0",
    journal = "Eur. Phys. J. C",
    volume = "80",
    number = "5",
    pages = "459",
    year = "2020"
}

@article{Altschul:2007vc,
    author = "Altschul, Brett",
    title = "{Astrophysical limits on Lorentz violation for pions}",
    eprint = "0712.1579",
    archivePrefix = "arXiv",
    primaryClass = "hep-ph",
    doi = "10.1103/PhysRevD.77.105018",
    journal = "Phys. Rev. D",
    volume = "77",
    pages = "105018",
    year = "2008"
}

@article{morozov:1992string,
  author       = {Morozov, A. Yu.},
  title        = {String theory: What is it?},
  journal      = {Soviet Physics Uspekhi},
  volume       = {35},
  number       = {8},
  pages        = {671--714},
  year         = {1992},
  doi          = {10.1070/PU1992v035n08ABEH002255},
  url          = {https://ufn.ru/en/articles/1992/8/c/}
}

@article{Caroll:2001,
  title = {Noncommutative Field Theory and Lorentz Violation},
  author = {Carroll, Sean M. and Harvey, Jeffrey A. and Kosteleck{\'y}, V. Alan and Lane, Charles D. and Okamoto, Takemi},
  journal = {Phys. Rev. Lett.},
  volume = {87},
  issue = {14},
  pages = {141601},
  numpages = {4},
  year = {2001},
  month = {Sep},
  publisher = {American Physical Society},
  doi = {10.1103/PhysRevLett.87.141601},
  url = {https://link.aps.org/doi/10.1103/PhysRevLett.87.141601}
}

@article{Koroteev:2009,
  title = {Spectra of field fluctuations in braneworld models with broken Lorentz invariance},
  author = {Koroteev, Peter and Libanov, Maxim},
  journal = {Phys. Rev. D},
  volume = {79},
  issue = {4},
  pages = {045023},
  numpages = {15},
  year = {2009},
  month = {Feb},
  publisher = {American Physical Society},
  doi = {10.1103/PhysRevD.79.045023},
  url = {https://link.aps.org/doi/10.1103/PhysRevD.79.045023}
}

@article{Gasser:1983yg,
    author = "Gasser, J. and Leutwyler, H.",
    title = "{Chiral Perturbation Theory to One Loop}",
    reportNumber = "CERN-TH-3689",
    doi = "10.1016/0003-4916(84)90242-2",
    journal = "Annals Phys.",
    volume = "158",
    pages = "142",
    year = "1984"
}

@book{Kuznetsov:2013sea,
    editor = "Kuznetsov, Alexander and Mikheev, Nickolay",
    title = "{Electroweak Processes in External Active Media}",
    doi = "10.1007/978-3-642-36226-2",
    isbn = "978-3-642-36225-5",
    series = "Springer Tracts in Modern Physics",
    volume = "252",
    year = "2013"
}

@article{Chadha:1982qq,
    author = "Chadha, S. and Nielsen, Holger Bech",
    title = "{LORENTZ INVARIANCE AS A LOW-ENERGY PHENOMENON}",
    reportNumber = "NBI-HE-82-42",
    doi = "10.1016/0550-3213(83)90081-0",
    journal = "Nucl. Phys. B",
    volume = "217",
    pages = "125--144",
    year = "1983"
}

@article{HOLDOM1986196,
title = {Two U(1)'s and e charge shifts},
journal = {Physics Letters B},
volume = {166},
number = {2},
pages = {196-198},
year = {1986},
issn = {0370-2693},
doi = {https://doi.org/10.1016/0370-2693(86)91377-8},
url = {https://www.sciencedirect.com/science/article/pii/0370269386913778},
author = {Bob Holdom}
}

@article{Brahm:1989jh,
    author = "Brahm, David E. and Hall, Lawrence J.",
    title = "{U(1)-prime DARK MATTER}",
    reportNumber = "LBL-27847, UCB-PTH-89/21",
    doi = "10.1103/PhysRevD.41.1067",
    journal = "Phys. Rev. D",
    volume = "41",
    pages = "1067",
    year = "1990"
}

@article{Dmitrieva:2026ges,
    author = "Dmitrieva, Ekaterina and Satunin, Petr",
    title = "{Constraints on millicharged particles from thunderstorms on the Solar system planets}",
    eprint = "2603.05338",
    archivePrefix = "arXiv",
    primaryClass = "hep-ph",
    reportNumber = "INR-TH-2026-003, NR-TH-2026-003",
    doi = "10.1140/epjc/s10052-026-15895-7",
    journal = "Eur. Phys. J. C",
    volume = "86",
    number = "7",
    pages = "781",
    year = "2026"
}

@article{Rubtsov:2012kb,
    author = "Rubtsov, Grigory and Satunin, Petr and Sibiryakov, Sergey",
    title = "{On calculation of cross sections in Lorentz violating theories}",
    eprint = "1204.5782",
    archivePrefix = "arXiv",
    primaryClass = "hep-ph",
    doi = "10.1103/PhysRevD.86.085012",
    journal = "Phys. Rev. D",
    volume = "86",
    pages = "085012",
    year = "2012"
}

@article{Hollowood:2009qz,
    author = "Hollowood, Timothy J. and Shore, Graham M. and Stanley, Ross J.",
    title = "{The Refractive Index of Curved Spacetime II: QED, Penrose Limits and Black Holes}",
    eprint = "0905.0771",
    archivePrefix = "arXiv",
    primaryClass = "hep-th",
    doi = "10.1088/1126-6708/2009/08/089",
    journal = "JHEP",
    volume = "08",
    pages = "089",
    year = "2009"
}

@article{Martynenko:2026yau,
  author        = {Martynenko, Nickolay S. and Rubtsov, Grigory I. and Satunin, Petr S. and Sharofeev, Andrey K. and Troitsky, Sergey V.},
  title         = {Constraining Lorentz invariance violation from the depth of air-shower maximum},
  journal       = {arXiv preprint arXiv:2608.05106},
  eprint        = {2608.05106},
  archivePrefix = {arXiv},
  primaryClass  = {astro-ph.HE},
  reportNumber  = {INR-TH-2026-007},
  month         = aug,
  year          = {2026}
}

@article{Satunin:2021vfx,
    author = "Satunin, Petr",
    title = "{Two-sided constraints on Lorentz invariance violation from Tibet-AS$\gamma $ and LHAASO very-high-energy photon observations}",
    eprint = "2106.06393",
    archivePrefix = "arXiv",
    primaryClass = "hep-ph",
    reportNumber = "INR-TH-2021-014",
    doi = "10.1140/epjc/s10052-021-09547-1",
    journal = "Eur. Phys. J. C",
    volume = "81",
    number = "8",
    pages = "750",
    year = "2021"
}

\end{document}